\documentclass{aa}
\usepackage{graphicx}
\usepackage{booktabs}
\usepackage{amssymb}
\usepackage{txfonts}
\usepackage{xcolor}
\usepackage{hyperref}
\usepackage{etoolbox}
\graphicspath{{figures/}}
\hypersetup{hidelinks}
\makeatletter
\patchcmd{\enddocument}{\makeatletter\input\jobname.aux}{\NAT@swatrue\let\bibcite\NAT@testdef\makeatletter\input\jobname.aux}{}{\PackageWarning{IC230724A}{Legacy AA bibliography hook not patched}}
\makeatother

\begin{document}

\title{Prolonged Gamma-Ray Activity and Very High Energy Emission from a Low-Luminosity HSP Blazar Coincident with IceCube-230724A}

\author{
  \href{https://orcid.org/0009-0004-3221-2603}{Xiong Jiang}\inst{1,2,3}
  \and
  \href{https://orcid.org/0000-0001-6614-3344}{Neng-Hui Liao}\inst{2}\thanks{Corresponding author: \email{nhliao@gzu.edu.cn}}
  \and
  \href{https://orcid.org/0009-0001-8197-9956}{Hao-Yi Huang}\inst{2}
  \and
  Wei Zhang\inst{2}
  \and
  \href{https://orcid.org/0009-0006-2363-119X}{Xing-Jian Wang}\inst{1,3}
  \and
  \href{https://orcid.org/0009-0005-1848-0553}{Hai Lei}\inst{4}
  \and
  \href{https://orcid.org/0009-0002-4513-4486}{Yang-Ji Li}\inst{5,6}
  \and
  \href{https://orcid.org/0000-0002-9758-5476}{Da-Ming Wei}\inst{1,3}\thanks{Corresponding author: \email{dmwei@pmo.ac.cn}}
}

\institute{
  Key Laboratory of Dark Matter and Space Astronomy, Purple Mountain Observatory, Chinese Academy of Sciences, Nanjing 210023, People’s Republic of China
  \and
  Department of Physics and Astronomy, College of Physics, Guizhou University, Guiyang 550025, China
  \and
  School of Astronomy and Space Science, University of Science and Technology of China, Hefei, Anhui 230026, People’s Republic of China
  \and
  School of Physics and Materials Science, Guangzhou University, Guangzhou 510006, People’s Republic of China
  \and
  Yunnan Observatories, Chinese Academy of Sciences, Kunming 650216, People’s Republic of China
  \and
  University of Chinese Academy of Sciences, Beijing 100049, People’s Republic of China
}

\date{Received ...; accepted ...}

\abstract
{Relatively low-luminosity, high-synchrotron-peaked (HSP)
BL Lac objects may contribute to the diffuse astrophysical
neutrino flux, although their role in high-energy neutrino
production remains uncertain.}
{We investigate the possible association between
IceCube-230724A and the HSP BL Lac object
3HSP J021216.9$-$022155 ($z=0.169$), which lies within
the updated 50\% localization region of this Gold
neutrino alert in the preliminary IceCat-2 data release.}
{We analyze long-term multiwavelength observations,
estimate chance spatial coincidence probabilities using
Monte Carlo simulations, and explore possible neutrino
production scenarios through representative one-zone
leptohadronic models.}
{The chance spatial coincidence probability is 6.45\%,
decreasing to 0.566\% under an exploratory, a posteriori
activity-based source selection that includes post-alert data.
Fermi Large Area Telescope observations reveal an
approximately two-year $\gamma$-ray high state encompassing
the neutrino arrival, with an average 0.1--500~GeV luminosity
of $\sim1.8\times10^{45}$~erg~s$^{-1}$, about eight times
its historical value, and a hardened photon index of
$1.76\pm0.08$.
Four photons above 100~GeV, including one reaching
$\sim431$~GeV, are associated with the source during
the broader period of enhanced $\gamma$-ray activity
preceding the neutrino arrival.
Elevated infrared emission around the neutrino event
and subsequent optical and X-ray brightening are also observed.
Our representative leptohadronic models yield conditional
IceCube detection probabilities of $\sim$2\% and 15\%
for the faint and enhanced X-ray states, respectively,
assuming two years of neutrino emission.
The enhanced-state baseline model yields a neutrino-to-$\gamma$-ray
luminosity ratio of $\sim0.46$ and a baryon loading factor of
$\sim2\times10^5$, albeit with substantial energetic requirements.}
{Although a physical association with IceCube-230724A
remains unconfirmed, the relatively low $\gamma$-ray luminosity,
prolonged high-energy activity, and large inferred baryon
loading of 3HSP J021216.9$-$022155 make it a valuable case
for investigating neutrino production in low-luminosity
HSP blazars and their potential contribution to the diffuse
astrophysical neutrino flux.}

\keywords{neutrinos -- galaxies: active -- gamma rays: galaxies -- BL Lacertae objects: individual: 3HSP J021216.9$-$022155}
\titlerunning{Prolonged gamma-ray activity of 3HSP J021216.9$-$022155}
\authorrunning{Jiang et al.}

\maketitle
\nolinenumbers

\section{Introduction} \label{sec:intro}

The detection of high-energy astrophysical neutrinos by IceCube
has opened a new window on hadronic particle acceleration
in extreme astrophysical environments
\citep[e.g.,][]{2013Sci...342E...1I,2015PhRvL.115h1102A}.
Blazars are promising extragalactic neutrino sources,
as relativistic protons in their jets can interact with
ambient photons or matter to produce high-energy neutrinos
\citep[e.g.,][]{1993A&A...269...67M,2014PhRvD..90b3007M,
2018ApJ...865..124M}.
Various leptohadronic models have been developed to explain
their electromagnetic and neutrino emission
\citep[e.g.,][]{2012A&A...546A.120D,2013ApJ...768...54B,
2015MNRAS.448..910C,2018ApJ...864...84K,2019ApJ...886...23X,2020ApJ...899..113P,2022MNRAS.509.2102G,2024A&A...683A.225S,2025ApJ...986..110J}.
Since neutrino production via photomeson ($p\gamma$)
interactions is accompanied by secondary electromagnetic
emission, multiwavelength observations provide important
constraints on neutrino production in blazar jets.

The association of IceCube-170922A with TXS 0506+056
during enhanced $\gamma$-ray activity, together with an
earlier neutrino excess in 2014--2015, provided observational
evidence for blazars as high-energy neutrino sources
\citep{2018Sci...361.1378I,2018Sci...361..147I}.
Several other blazars have subsequently been identified
as potential neutrino counterparts, exhibiting diverse
luminosities, spectral properties, and variability patterns
\citep[e.g.,][]{2016NatPh..12..807K,2019ApJ...880..103G,
2020ApJ...893..162F,2020A&A...640L...4G,2022ApJ...932L..25L,
2023MNRAS.519.1396S,2023ApJ...954...70A,2024ApJ...965L...2J,2024MNRAS.527.8746P}.
Of particular interest are high-synchrotron-peaked (HSP)
BL Lac objects ($\nu_{\rm syn,peak}>10^{15}$~Hz;
\citealt{2010ApJ...716...30A}), whose UV and X-ray
synchrotron photons can serve as targets for photohadronic
interactions. 
A possible spatial correlation between IceCube neutrinos
and intermediate- and high-synchrotron-peaked blazars
\citep{2020MNRAS.497..865G}, together with the hard X-ray
flare of the extreme HSP blazar 3HSP J095507.9$+$355101
shortly after IceCube-200107A
\citep{2020A&A...640L...4G,2020ApJ...899..113P},
has motivated further investigations of neutrino production
in this population
\citep[e.g.,][]{2024A&A...689A.147R}.

Despite constraints from stacking analyses and the absence
of significant neutrino multiplets
\citep{2017ApJ...835...45A,2020ApJ...890...25Y},
relatively low-luminosity BL Lacs may contribute
substantially to the diffuse astrophysical neutrino flux
if they possess sufficiently large baryon loading factors
\citep{2019ApJ...871...41P}.
Within the framework of the blazar sequence,
\citet{2019ApJ...871...41P} further predicted that detectable
$\gamma$-ray--neutrino associations are dominated by nearby
BL Lacs with characteristic $\gamma$-ray luminosities of
$L_{\gamma}\sim10^{45}$~erg~s$^{-1}$ and redshifts of
$z\sim0.1$.
Several neutrino-candidate blazars also exhibit relatively
high synchrotron peak frequencies for their $\gamma$-ray
luminosities, although the statistical significance of
this trend remains inconclusive
\citep{2022MNRAS.509.4620S}.
These findings motivate detailed multiwavelength studies
of individual low-luminosity HSP blazars to constrain
the physical conditions for neutrino production.

On 2023 July 24 at 01:49:13.38 UT, IceCube detected
a high-energy track-like neutrino event,
IceCube-230724A,%
\footnote{\url{https://gcn.nasa.gov/circulars/34265};
\url{https://gcn.gsfc.nasa.gov/notices_amon_g_b/138181_66037171.amon}}
selected by the Gold alert stream, with a reported
energy estimate of $\sim191$~TeV and an
astrophysical signalness of approximately 53\%.
A possible association between this event and the optical
activity of the relatively low-luminosity HSP BL Lac
object 3HSP J021216.9$-$022155 was previously suggested
by \citet{2026A&A...708A.383K}, although the source
was located outside the GCN/AMON Rev.~1 90\%
localization region.
Their study focused on optical variability, while
the long-term $\gamma$-ray evolution and VHE emission
of this source warrant further investigation.
The source has a spectroscopically measured redshift
of $z=0.169$ \citep{2021AJ....162..177P} and an archival
synchrotron peak frequency of
$\log_{10}(\nu_{\rm syn,peak}/{\rm Hz})=17.1$
\citep{2020A&A...642A.141G}.
Interestingly, the refined localization provided in
the preliminary IceCat-2 data release
\citep{2025arXiv250706176Z,IceCat2Data2025}
yields 50\% and 90\% containment regions of only
0.42 and 1.18~deg$^2$, respectively, with the blazar
lying within the 50\% containment region.
Such high-energy neutrino alerts combining relatively
high astrophysical signalness with small localization
uncertainties are infrequent, offering valuable
opportunities to identify potential electromagnetic
counterparts.
The improved spatial coincidence motivates a detailed
reassessment of the possible association, particularly
through an investigation of the high-energy emission
and its temporal evolution.

In this paper, we investigate the long-term
multiwavelength behavior of 3HSP J021216.9$-$022155,
with particular emphasis on its prolonged $\gamma$-ray
activity, spectral evolution, and very-high-energy
(VHE) emission around the neutrino event.
We further perform leptohadronic modeling of its
broadband spectral energy distribution (SED) to constrain
the physical conditions for neutrino production and
discuss the implications for the contribution of
relatively low-luminosity HSP blazars to the diffuse
astrophysical neutrino flux.

Throughout this paper, we adopt a flat $\Lambda$CDM cosmology 
with $\Omega_{\rm M}=0.32$, $\Omega_{\Lambda}=0.68$, and 
$H_0=67$~km~s$^{-1}$~Mpc$^{-1}$ 
\citep{2014A&A...571A..16P}.

\begin{figure*}
    \centering
    \includegraphics[width=0.68\textwidth]{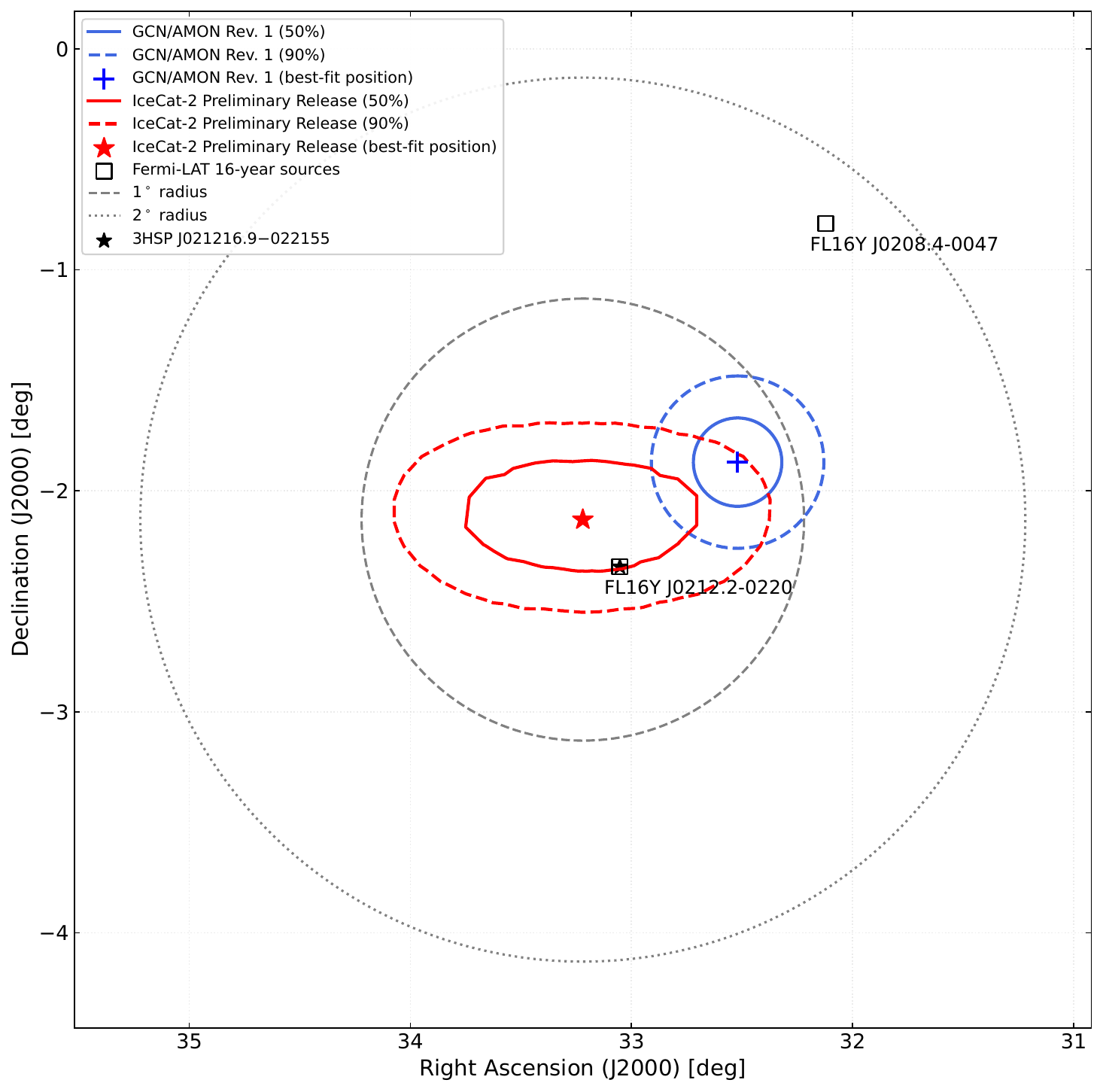}
    \caption{Sky localization of IceCube-230724A and the positions of nearby Fermi-LAT sources. The blue solid and dashed circles represent the 50\% and 90\% statistical containment regions from GCN/AMON Rev. 1, respectively, with the blue cross marking the best-fit position. The red solid and dashed contours show the corresponding 50\% and 90\% localization regions from the IceCat-2 Preliminary Release, with the red star indicating its best-fit position. The open squares represent nearby sources from the 16-year Fermi-LAT source catalog (FL16Y). The gray dashed and dotted circles indicate angular radii of 1$^\circ$ and 2$^\circ$, respectively, centered on the IceCat-2 best-fit position. The black star marks the position of 3HSP J021216.9$-$022155. All coordinates are given in the J2000 reference frame.}
    \label{f_localization}
\end{figure*}

\section{Observations and Data Analysis}
\subsection{Fermi-LAT Observations and Data Analysis}
\label{sec:fermi}

We analyzed approximately 17 years of \textit{Fermi}-LAT
Pass 8 data starting from 2008 August 5.
The target, 3HSP J021216.9$-$022155, is designated as
FL16Y J0212.2$-$0220 in the \textit{Fermi}-LAT 16-year
Source List (FL16Y; \citealt{2026arXiv260222148B}).
SOURCE-class events ({\tt evclass=128}, {\tt evtype=3})
in the 0.1--500~GeV energy range were selected within
a $10^{\circ}$ region of interest (ROI) centered on
the target, with a zenith angle cut of $90^{\circ}$
and quality cuts
({\tt DATA\_QUAL==1 \&\& LAT\_CONFIG==1}).%
\footnote{\url{https://fermi.gsfc.nasa.gov/ssc/data/analysis/scitools/lat_data_selection.html}}

The source model was constructed using FL16Y
\citep{2022ApJS..260...53A,2026arXiv260222148B},
together with the Galactic and isotropic diffuse
emission templates ({\tt gll\_iem\_v07} and
{\tt iso\_P8R3\_SOURCE\_V3\_v1}, respectively).%
\footnote{\url{https://fermi.gsfc.nasa.gov/ssc/data/access/lat/BackgroundModels.html}}
We performed maximum likelihood analysis with the 
spectral parameters of sources within the ROI and 
the normalizations of the diffuse components left free.
The remaining parameters were fixed to their catalog values.
Additional sources with ${\rm TS}>25$ in the residual 
TS maps were included in the model, where 
${\rm TS}=2\ln(\mathcal{L}_1/\mathcal{L}_0)$ 
\citep{1996ApJ...461..396M}.
For time bins with low detection significance, 
95\% confidence-level flux upper limits were calculated.

\begin{figure*}
    \centering
    \includegraphics[width=0.84\textwidth]{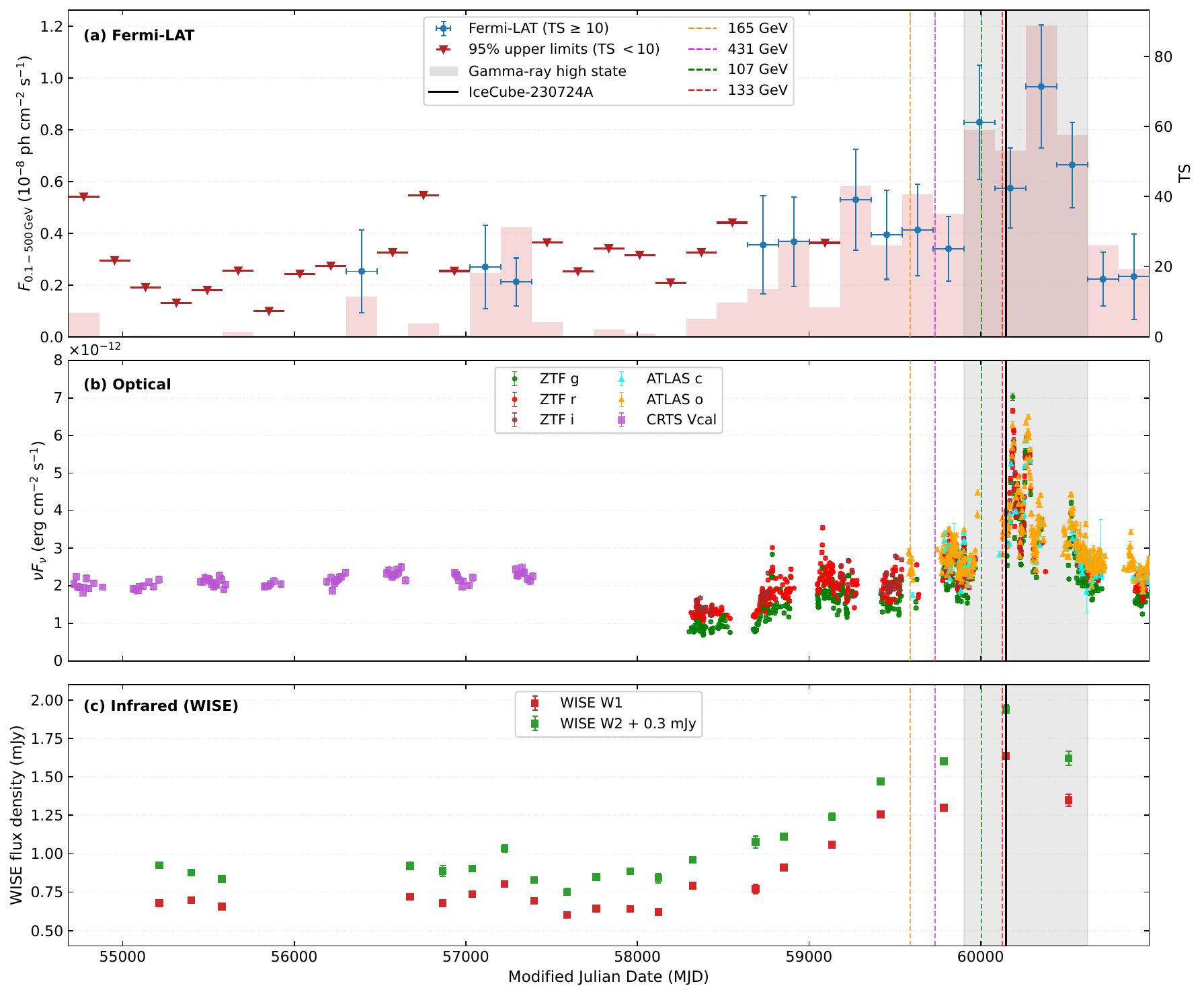}
    \par\includegraphics[width=0.84\textwidth]{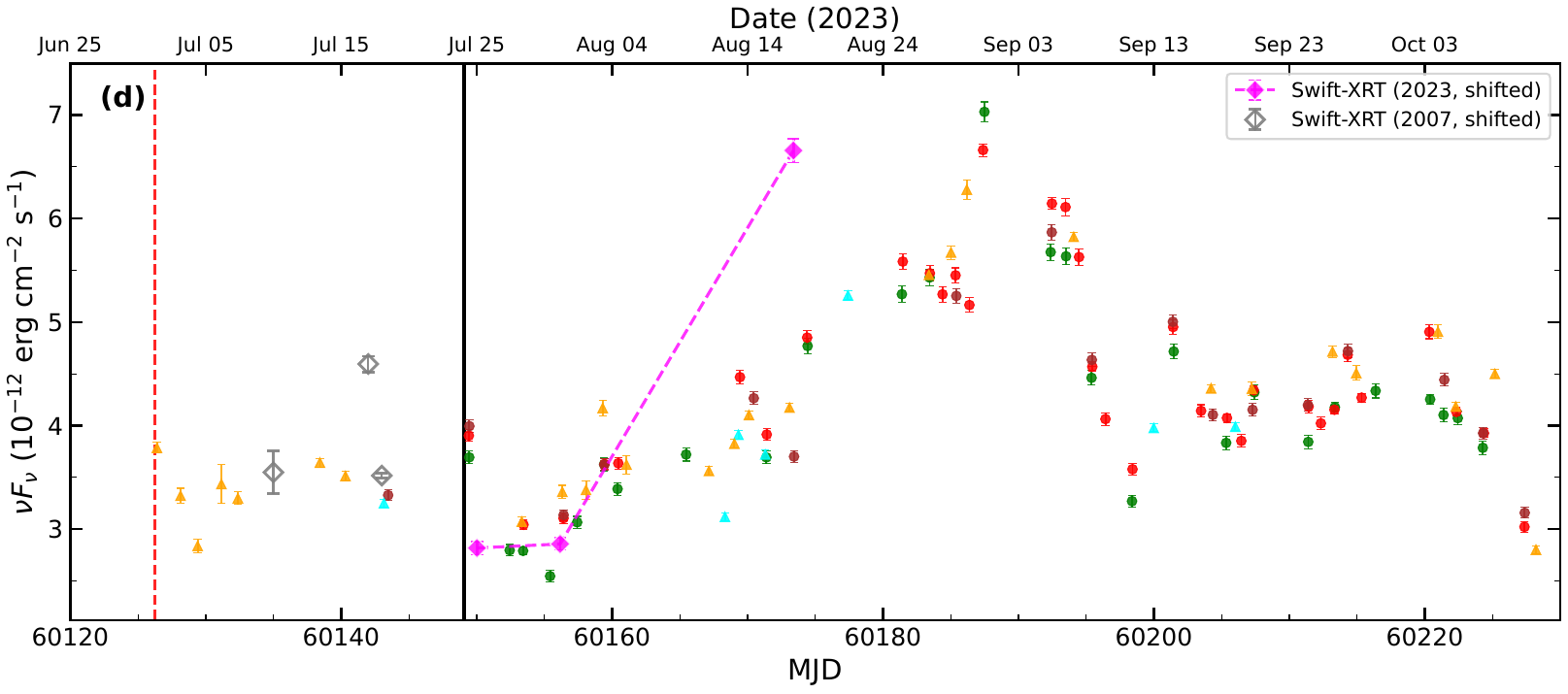}
    \caption{Multiwavelength light curves of 3HSP J021216.9$-$022155. (a) Fermi-LAT $\gamma$-ray light curve in the 0.1--500 GeV energy range, constructed using 180-day time bins. Blue circles represent significant detections
    (TS $\geq10$), while red downward triangles
    indicate 95\% confidence-level flux upper limits
    for bins with TS $<10$. The shaded red histogram represents the TS values, shown against the right-hand vertical axis. (b) Optical light curves from ZTF ($g$, $r$, and $i$ bands), ATLAS ($c$ and $o$ bands), and CRTS ($V_{\rm cal}$ band), presented in terms of $\nu F_\nu$. Different marker shapes distinguish the three optical surveys: circles for ZTF, triangles for ATLAS, and squares for CRTS. (c) Infrared light curves from WISE in the W1 and W2 bands, with the W2 flux densities shifted upward by 0.3 mJy for clarity. In all three panels, the gray shaded region indicates the prolonged $\gamma$-ray high state identified through the Bayesian-block analysis ($\mathrm{MJD}=59903$--$60623$), and the solid black vertical line marks the arrival time of the IceCube-230724A neutrino alert. The vertical dashed lines indicate the arrival times of the four highest-energy photons considered in this work: 165 GeV (orange), 431 GeV (magenta), 107 GeV (green), and 133 GeV (red). Panels (a)--(c) share the same MJD axis.
    The lower panel (d) shows a zoomed-in view of the
    optical and X-ray light curves around IceCube-230724A
    (MJD 60120--60230). The Swift-XRT measurements are presented as
    $\nu F_\nu$ at 1~keV.
    For visual clarity, all Swift-XRT fluxes are shifted
    upward by $2\times10^{-12}$~erg~cm$^{-2}$~s$^{-1}$,
    with the 2007 archival measurements additionally
    shifted forward in time by 5840 days.
    The dashed line connecting the 2023 XRT measurements
    serves only as a guide to the eye.}
    \label{f_lightcurves}
\end{figure*}

We adopt a bin size of 180 days to balance temporal
resolution and photon statistics, given the relatively
faint $\gamma$-ray emission of the source.
The resulting $\gamma$-ray light curve
(Figure~\ref{f_lightcurves}(a)) reveals prolonged
activity around IceCube-230724A.
Using the Bayesian Blocks algorithm
\citep{2013ApJ...764..167S} with the
Gaussian-measurement fitness function and a nominal
false-alarm probability parameter of $p_0=0.05$,
we identify a high state extending from MJD~59903
to 60623, encompassing the neutrino arrival and
lasting approximately two years.

During this high state, the source is detected with
${\rm TS}=233$, a photon flux of
$(7.0\pm1.2)\times10^{-9}$~ph~cm$^{-2}$~s$^{-1}$,
an energy flux of
$(2.1\pm0.4)\times10^{-11}$~erg~cm$^{-2}$~s$^{-1}$,
and a photon index of $\Gamma=1.76\pm0.08$.
In contrast, our analysis of the first 12 years of
LAT observations yields a photon flux of
$(2.3\pm0.5)\times10^{-9}$~ph~cm$^{-2}$~s$^{-1}$,
an energy flux of
$(2.8\pm0.6)\times10^{-12}$~erg~cm$^{-2}$~s$^{-1}$,
and a photon index of $\Gamma=2.10\pm0.11$.
The derived fluxes are consistent within uncertainties
with those reported in the 4LAC-DR3 catalog
\citep{2022ApJS..263...24A}.
The high state thus exhibits an approximately threefold
increase in photon flux and an eightfold increase
in energy flux, accompanied by spectral hardening of
$\Delta\Gamma=0.34\pm0.14$ ($\sim2.5\sigma$),
assuming independent statistical uncertainties
in the two photon indices.
The isotropic $\gamma$-ray luminosity in the
0.1--500~GeV band increases from
$\sim2.4\times10^{44}$~erg~s$^{-1}$
averaged over the first 12 years of LAT observations
to $\sim1.8\times10^{45}$~erg~s$^{-1}$
during the high state.

Using the {\tt gtsrcprob} tool, we identified four 
very-high-energy (VHE; $E>100$~GeV) photons with 
source association probabilities exceeding 99\%. 
Their energies are approximately 165, 431, 107, 
and 133~GeV in chronological order.
All four photons arrived during the broader period 
of enhanced $\gamma$-ray activity preceding IceCube-230724A 
(Figure~\ref{f_lightcurves}).
The two most energetic photons preceded the 
Bayesian-block high state, whereas the other two 
were detected within it, with the 133~GeV photon 
arriving only 23 days before the neutrino event.

\subsection{Optical Observations}
\label{sec:optical}

We collected archival optical photometric data from the 
Catalina Real-time Transient Survey 
(CRTS; \citealt{2009ApJ...696..870D}), the Asteroid 
Terrestrial-impact Last Alert System 
(ATLAS; $c$ and $o$ bands; \citealt{2018PASP..130f4505T}), 
and the Zwicky Transient Facility 
(ZTF; $g$, $r$, and $i$ bands; 
\citealt{2019PASP..131a8003M}).
As shown in Figure~\ref{f_lightcurves} (b), the source exhibits 
optical variability on multiple timescales, with a 
pronounced optical outburst following the arrival of 
IceCube-230724A and occurring within the prolonged 
$\gamma$-ray high state.

\subsection{Mid-infrared Observations}
\label{sec:wise}

We collected mid-infrared photometric data in the $W1$
(3.4~$\mu$m) and $W2$ (4.6~$\mu$m) bands from
\textit{WISE} \citep{2010AJ....140.1868W} and NEOWISE
\citep{2014ApJ...792...30M}, covering 2010--2024.
Single-exposure (Level 1b) photometry was retrieved from
the NASA/IPAC Infrared Science Archive.
After quality filtering and outlier rejection, we grouped
the measurements into survey epochs separated by
approximately six months and converted the median
magnitudes into flux densities.

As shown in Figure~\ref{f_lightcurves} (c), the infrared flux densities
in both bands gradually increased from MJD~$\sim58000$,
preceding the $\gamma$-ray high state.
Both bands reached their highest observed flux densities
around the arrival of IceCube-230724A before subsequently
declining, with the peak $W1$ flux density approximately
2.5 times its historical level.
This long-term enhancement indicates that the elevated
activity was not confined to the $\gamma$-ray band.

\subsection{Swift-XRT Observations}

The source was observed by the X-Ray Telescope
(XRT; \citealt{2005SSRv..120..165B}) on board the
\textit{Neil Gehrels Swift Observatory} at 21:21 UT
on 2023 July 24, 00:35 UT on July 31, and 02:00 UT
on August 17, with observing time spans of
approximately 6.6, 6.9, and 14.6 hr, respectively.
The first observation began approximately 19.5 hr
after the arrival of IceCube-230724A.
Archival observations from 2007 July were also analyzed
to characterize the historical X-ray emission.
The data were processed using the standard
{\tt xrtpipeline} task in {\tt HEASoft}, and the
extracted spectra were fitted in the 0.3--10~keV
energy range with a Galactic-absorbed power-law
model using {\tt XSPEC} \citep{1996ASPC..101...17A},
with the hydrogen column density fixed at
$N_{\rm H}=2.45\times10^{20}$~cm$^{-2}$.

As shown in Figure~\ref{f_lightcurves}~(d), the X-ray flux remained
at a similar level on July 24 and 31, but increased
by a factor of approximately five on August 17,
24 days after the neutrino arrival.
The corresponding photon indices are
$2.65\pm0.15$, $2.52\pm0.12$, and $2.20\pm0.05$,
respectively, indicating spectral hardening during
the X-ray brightening.
This X-ray enhancement coincided with the rising
phase of the optical outburst.

\subsection{Possible Association with IceCube-230724A}
\label{sec:association}

IceCube-230724A is a Gold neutrino alert with an astrophysical
signalness of 53\%. The updated 50\% and 90\% localization regions cover
approximately 0.42 and 1.18~deg$^2$, respectively,
with 3HSP J021216.9$-$022155 lying within the former
(see Figure~\ref{f_localization}).

To estimate the probability of a chance spatial coincidence,
we performed $10^5$ Monte Carlo simulations using the
FL16Y source list \citep{2026arXiv260222148B}.
In each realization, the right ascension of the neutrino
localization region was randomized while preserving its
contour geometry and declination to account for the
declination dependence of the IceCube sensitivity.
The chance coincidence probability was calculated
as $p=(M+1)/(N+1)$, where $N$ is the total number
of simulations and $M$ is the number of realizations
in which at least one source from the sample under
consideration falls within the simulated localization
region.
For the full FL16Y sample, we obtained
$p_{50}=0.0645$ and $p_{90}=0.1644$.

Motivated by the prolonged enhancement in $\gamma$-ray
emission, we further selected sources whose mean photon
flux during the final two years of FL16Y observations
exceeded twice their 16-year average, i.e.,
$R_{16}=\overline{F}_{2}/\overline{F}_{16}>2$.
Our target exhibits $R_{16}\simeq2.83$.
Applying this criterion uniformly to the FL16Y sample
yields lower chance coincidence probabilities of
$p_{50}=0.00566$ and $p_{90}=0.01578$.
These probabilities should be regarded as exploratory
conditional estimates, given the a posteriori selection
criterion and the inclusion of observations after
the neutrino arrival.

The multiwavelength light curves (Figure~\ref{f_lightcurves})
reveal prolonged $\gamma$-ray activity accompanied
by a gradual enhancement in the infrared and optical
emission toward the neutrino epoch.
Following the neutrino arrival, the optical flux
initially declined, while the first two Swift-XRT
observations revealed a relatively faint X-ray state.
The subsequent optical brightening was accompanied
by enhanced X-ray emission on August 17
(Figure~\ref{f_lightcurves} (d)), indicating renewed
multiwavelength activity.

\section{Spectral Energy Distribution Modeling}
\label{sec:sed}

We employ a one-zone leptohadronic model implemented
in the numerical code AM$^3$ \citep{2024ApJS..275....4K}.
The emission region is modeled as a homogeneous sphere
of radius $R'$ with a tangled magnetic field $B'$,
moving along the jet with a bulk Lorentz factor
$\Gamma_{\rm j}$ and a Doppler factor $\delta$.
Primed quantities denote those in the comoving frame.
Electrons and protons are continuously injected
with a power-law distribution and an exponential cutoff,
\begin{equation}
Q'_i(\gamma'_i) =
Q'_{i,0}(\gamma'_i)^{-s_i}
\exp\left(-\frac{\gamma'_i}{\gamma'_{i,\max}}\right),
\quad \gamma'_i \geq \gamma'_{i,\min},
\label{eq:particle_injection}
\end{equation}
where $i=e,p$ denotes electrons and protons, respectively,
$s_i$ is the injection spectral index, and
$\gamma'_{i,\min}$ and $\gamma'_{i,\max}$ are the minimum
and characteristic cutoff Lorentz factors.
The normalization is determined by the comoving
injection luminosity,
\begin{equation}
L'_{i,\rm inj} =
\frac{4\pi R'^3}{3}
\int_{\gamma'_{i,\min}}^{\infty}
Q'_i(\gamma'_i)\gamma'_i m_i c^2
\,d\gamma'_i,
\label{eq:injection_luminosity}
\end{equation}
where $Q'_i$ is the injection rate per unit volume
and Lorentz factor, and $m_i$ is the particle rest mass.
The particle escape timescale is set to
$t'_{\rm esc}=R'/c$.
Given the degeneracies among the model parameters
and the limited temporal coverage of the multiwavelength
observations, we adopt representative parameter sets
to explore possible neutrino production scenarios
rather than uniquely determine the physical parameters.
To reduce the number of free parameters, we adopt
$\Gamma_{\rm j}=\delta=10$ and fix
$R'=10^{16}$~cm and
$\gamma'_{e,\min}=\gamma'_{p,\min}=1$.
The proton injection spectral index is fixed at
$s_p=2$ in the baseline model.

The model includes synchrotron radiation, inverse Compton
(IC) scattering, $p\gamma$ interactions, Bethe--Heitler (BH)
pair production, photon--photon pair production, and the
radiation of secondary particles.
Extragalactic background light (EBL) attenuation is
accounted for using the model of
\citet{2011MNRAS.410.2556D}.

\begin{figure*}
    \centering
    \includegraphics[width=0.85\textwidth]{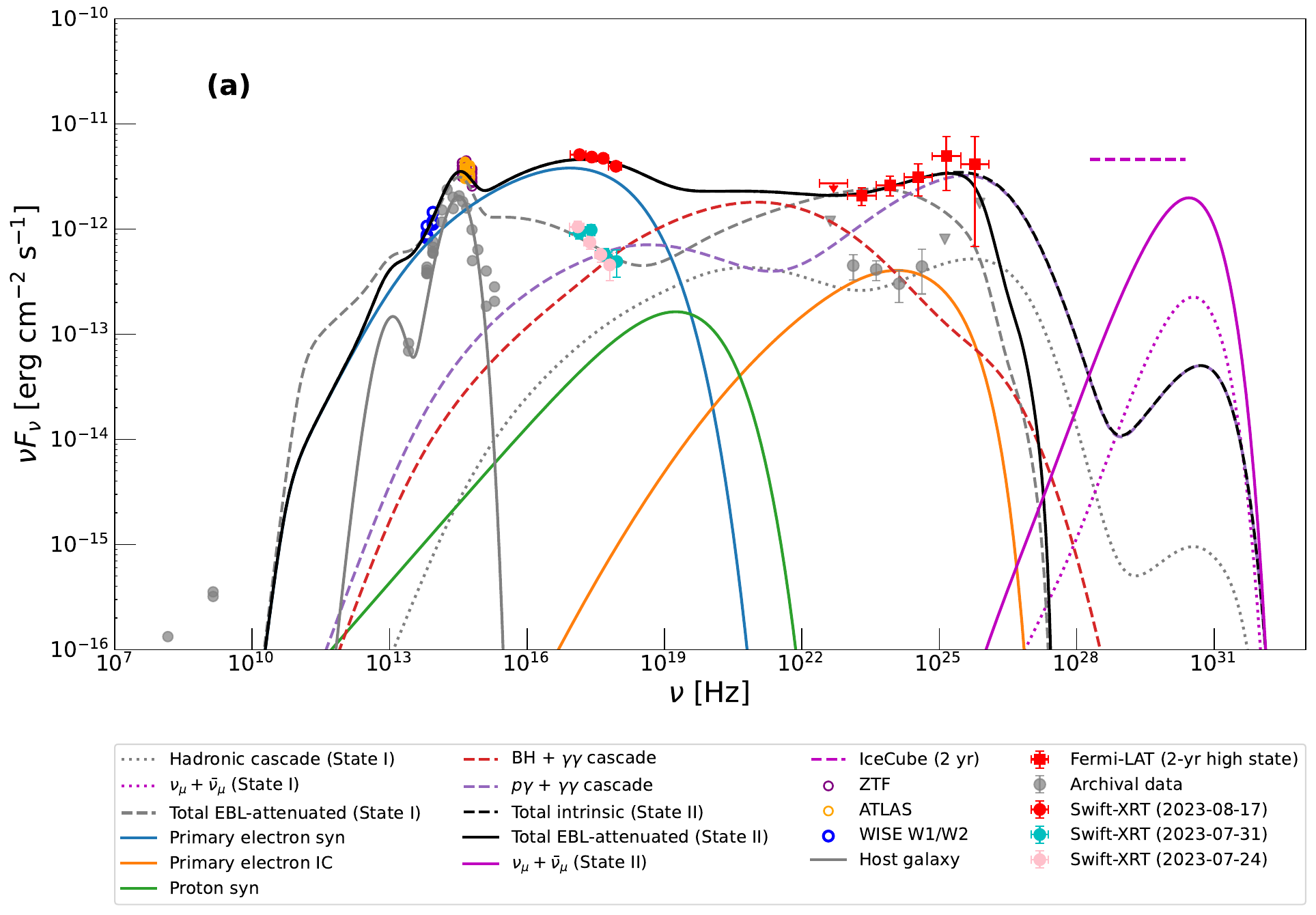}
    \par\includegraphics[width=0.85\textwidth]{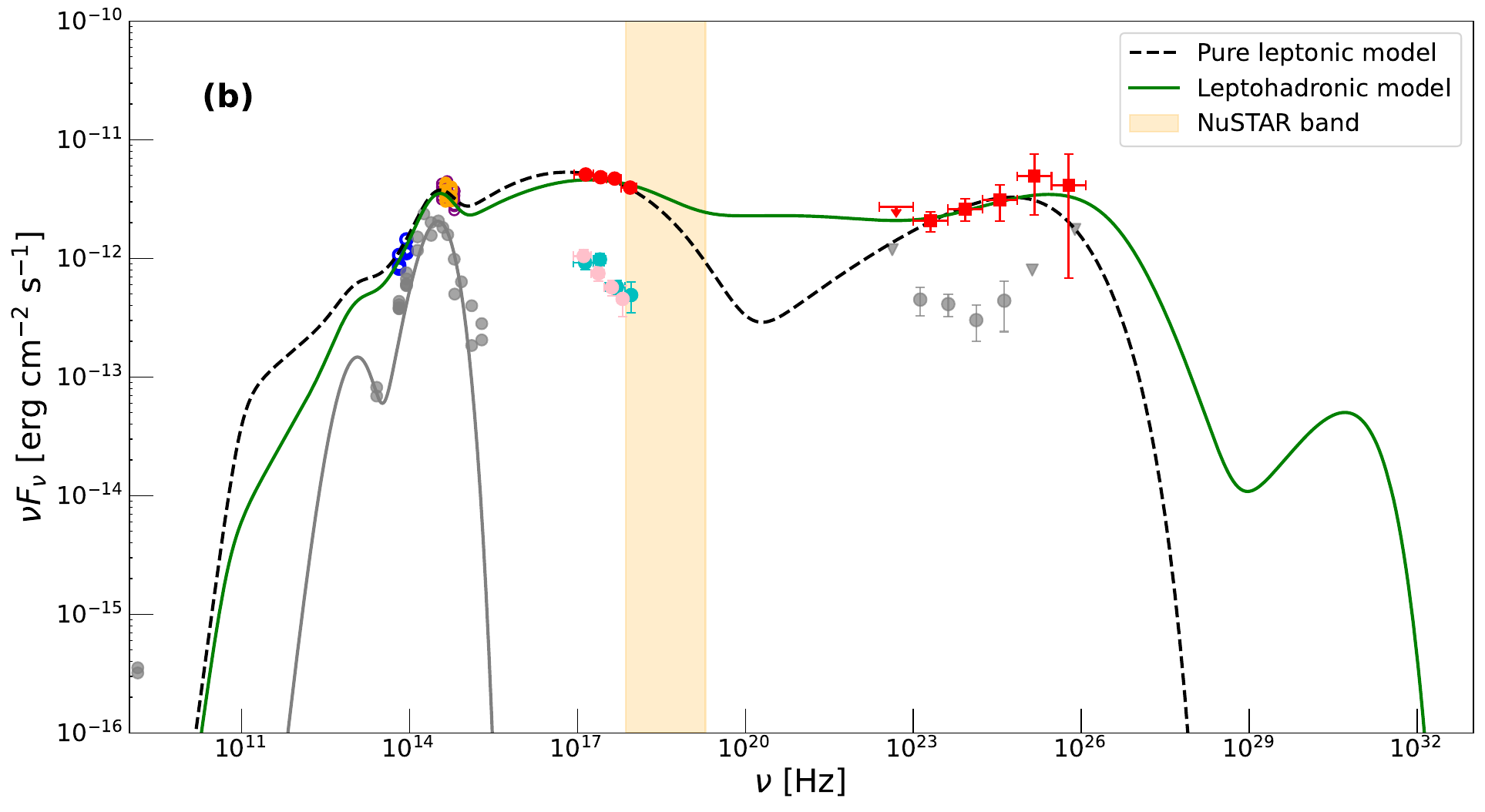}
    \caption{
    The broadband SED of 3HSP J021216.9$-$022155 and
    the corresponding radiative models.
    The X-ray measurements obtained on 2023 July 24
    and 31 represent the faint X-ray state (State I),
    while those obtained on August 17 represent the
    enhanced X-ray state (State II).
    (a) The leptohadronic models for States I and II,
    with individual radiative components shown for State II.
    The blue and orange solid curves represent the
    primary-electron synchrotron and IC components,
    respectively, while the green solid curve represents
    proton synchrotron emission.
    The red and purple dashed curves show the
    electromagnetic cascades initiated by BH pair
    production and $p\gamma$ interactions, respectively.
    The gray solid curve represents the host-galaxy
    thermal emission.
    The black dashed and solid curves indicate the total
    intrinsic and EBL-attenuated emission of State II,
    respectively.
    The magenta solid curve represents the muon-neutrino
    and antineutrino flux of State II, while the magenta dashed line, 
    labeled ``IceCube (2 yr)'',
    indicates the reference neutrino flux corresponding
    to one expected IceCube event over a two-year
    emission period.
    For State I, the gray dashed curve represents the
    total EBL-attenuated emission, while the gray and
    magenta dotted curves represent the hadronic cascade
    and neutrino emission, respectively.
    (b) Comparison between the pure leptonic and
    leptohadronic models for State II.
    The black dashed and green solid curves represent
    the pure leptonic and leptohadronic models,
    respectively, without EBL attenuation.
    The shaded orange region indicates the NuSTAR
    energy band.
    The observational data are shown in both panels
    for comparison, with downward-pointing triangles
    indicating upper limits.
}
    \label{f_SED}
\end{figure*}

To explore the dependence of neutrino production on
the X-ray emission, we constructed two broadband SEDs
(Figure~\ref{f_SED}).
State I incorporates the Swift-XRT spectra obtained
on 2023 July 24 and 31, shortly after IceCube-230724A,
whereas State II adopts the enhanced X-ray spectrum
obtained on August 17.
Both X-ray states occur within the prolonged
$\gamma$-ray high state and are distinguished because
the X-ray emission provides important constraints on
secondary electromagnetic cascades.
For each state, we used nearly contemporaneous optical
measurements from ZTF and ATLAS.
Owing to the sparse infrared sampling and limited LAT
photon statistics on shorter timescales, both SEDs
adopt the NEOWISE measurements near 2023 July 24
and the average $\gamma$-ray spectrum during the
approximately two-year high state.
These SEDs therefore represent illustrative emission
scenarios rather than strictly simultaneous
broadband measurements.

\subsection{Modeling Results}
\label{sec:modeling_results}

The baseline leptohadronic model for the enhanced
X-ray state (State II) is shown in Figure~\ref{f_SED}(a),
with the model parameters for both states listed in
Table~\ref{t1}.
The infrared-to-soft-X-ray emission is dominated by
primary electron synchrotron radiation, while
Bethe--Heitler pair production and photopion-induced
cascades account for the hard X-ray--MeV and GeV
$\gamma$-ray emission, respectively.
A similar radiative decomposition was found in
Model A ($B'=100$~G) of 3HSP J095507.9$+$355101
\citep{2020ApJ...899..113P}.
Primary electron inverse Compton scattering and
proton synchrotron radiation contribute relatively
little to the broadband emission.
For comparison, the total EBL-attenuated emission,
hadronic cascade emission, and neutrino spectrum
for State I are also shown in Figure~\ref{f_SED}(a).
The State I model underpredicts the two highest-energy
LAT data points and accommodates a smaller hadronic
contribution than the State II model.
The synchrotron peak frequency inferred from our
SED modeling increases from $\sim10^{16}$~Hz in
State I to $\sim10^{17}$~Hz in State II, consistent
with the observed X-ray spectral hardening.

Figure~\ref{f_SED}(b) compares the intrinsic
spectra of the leptohadronic and purely leptonic models,
without EBL attenuation.
Both models can reproduce the available broadband
observations, which do not require a hadronic
contribution.
However, the leptohadronic model predicts additional
cascade emission in the hard X-ray--MeV band,
potentially hardening the X-ray spectrum, and
substantially enhanced intrinsic TeV $\gamma$-ray
emission.
These spectral differences provide potential
observational diagnostics of hadronic emission.

For State II, the jet powers carried by the magnetic
field, electrons, and protons are
$L_B^k\simeq8.4\times10^{43}$,
$L_e^k\simeq4.5\times10^{42}$, and
$L_p^k\simeq3.6\times10^{48}$~erg~s$^{-1}$,
respectively.
The model parameters are summarized in
Table~\ref{t1}.
The jet is strongly proton-dominated, posing a
substantial energetic challenge (see
Section~\ref{sec:energetics}).

The expected number of muon neutrinos and antineutrinos
detected by IceCube is estimated by convolving the
predicted neutrino spectrum with the GFU Gold
effective area,
\begin{equation}
N_{\nu_\mu+\bar{\nu}_\mu}
= \Delta T_{\rm obs}
\int_{E_{\min}}^{E_{\max}}
A_{\rm eff}^{\rm GFU,Gold}(E_\nu,\delta_{\rm dec})
\phi_{\nu_\mu+\bar{\nu}_\mu}(E_\nu)
\,dE_\nu,
\label{eq:neutrino_events}
\end{equation}
where $\delta_{\rm dec}$ is the source declination,
$\phi_{\nu_\mu+\bar{\nu}_\mu}$ is the differential
muon-neutrino plus antineutrino flux assuming equal
flavor ratios at Earth, and the integration range
of 80~TeV--8~PeV is adopted for the Gamma-ray
Follow-up (GFU) Gold channel
\citep{2023ApJS..269...25A}.
Assuming an emission duration of $\Delta T_{\rm obs}=2$~yr,
State II yields $N_{\nu_\mu+\bar{\nu}_\mu}\simeq0.157$,
corresponding to a detection probability of
$P(N\geq1)=1-\exp(-N)\simeq15\%$.
In contrast, the representative model for the faint
X-ray state (State I) yields a detection probability
of approximately 2\% under the same assumptions.
Within the adopted leptohadronic models, the enhanced
X-ray state thus accommodates a substantially higher
neutrino flux.

\begin{table}[ht]
    \centering
    \caption{Parameters of the representative leptohadronic
    models for States I and II}
    \label{t1}
    \small
    \begin{tabular}{lcc}
        \toprule
        Parameter & State I & State II \\
        \midrule
        $\delta$                   & 10 & 10 \\
        $R'$ (cm)                  & $1\times10^{16}$ & $1\times10^{16}$ \\
        $B'$ (G)                   & 0.3 & 1.5 \\
        $\gamma'_{e,\min}$         & 1 & 1 \\
        $\gamma'_{e,\max}$         & $3\times10^{5}$ & $2\times10^{5}$ \\
        $s_e$                      & 2.2 & 1.4 \\
        $\gamma'_{p,\min}$         & 1 & 1 \\
        $\gamma'_{p,\max}$         & $3\times10^{7}$ & $3\times10^{7}$ \\
        $s_p$                      & 2.0 & 2.0 \\
        \midrule
        $L'_{e,\mathrm{inj}}$ (erg s$^{-1}$)
                                   & $4.5\times10^{42}$ & $4.7\times10^{41}$ \\
        $L'_{p,\mathrm{inj}}$ (erg s$^{-1}$)
                                   & $2.3\times10^{46}$ & $5.1\times10^{46}$ \\
        $L_B^k$ (erg s$^{-1}$)     & $3.4\times10^{42}$ & $8.4\times10^{43}$ \\
        $L_e^k$ (erg s$^{-1}$)     & $2.9\times10^{44}$ & $4.5\times10^{42}$ \\
        $L_p^k$ (erg s$^{-1}$)     & $1.6\times10^{48}$ & $3.6\times10^{48}$ \\
        \bottomrule
    \end{tabular}
    \tablefoot{
    The jet powers are estimated as
    $L_i^k=\pi R'^2\Gamma_{\rm j}^2cU'_i$
    ($i=B,e,p$), where $U'_i$ is the corresponding
    comoving energy density.
    }
\end{table}

\section{Discussion}
\label{sec:discussion}

\subsection{A Candidate Neutrino Counterpart with
Prolonged Gamma-Ray Activity}

The spatial coincidence and prolonged multiwavelength
activity of 3HSP J021216.9$-$022155 make it an interesting
candidate counterpart to IceCube-230724A.
For the updated 50\% localization region, the chance
spatial coincidence probability is 6.45\% for the
full FL16Y sample.
The lower value of 0.566\% obtained for the
activity-selected sample is exploratory, as the
selection criteria were motivated by the properties
of the target and include post-alert observations.
Although these statistical results are insufficient
to establish a physical association, the sustained
hard-spectrum $\gamma$-ray activity and the detection
of VHE photons preceding the neutrino arrival motivate
further investigation.

Unlike the relatively concentrated multiwavelength
outburst of PKS 0735+178 around IceCube-211208A
\citep{2023MNRAS.519.1396S}, or the enhanced $\gamma$-ray
activity of TXS 0506+056 lasting several months around
IceCube-170922A \citep{2018Sci...361.1378I},
our source exhibited a $\gamma$-ray high state lasting
approximately two years.
Such prolonged activity may provide an extended
window for neutrino production if efficient proton
acceleration and photohadronic interactions persist.
The diversity of these activity patterns suggests
that potential neutrino production in blazars is not
necessarily restricted to short-lived $\gamma$-ray
flares.

\begin{figure*}[t]
    \centering
    \begin{minipage}[c]{0.46\textwidth}
        \centering
        \includegraphics[
            width=\linewidth,
            height=0.78\textheight,
            keepaspectratio
        ]{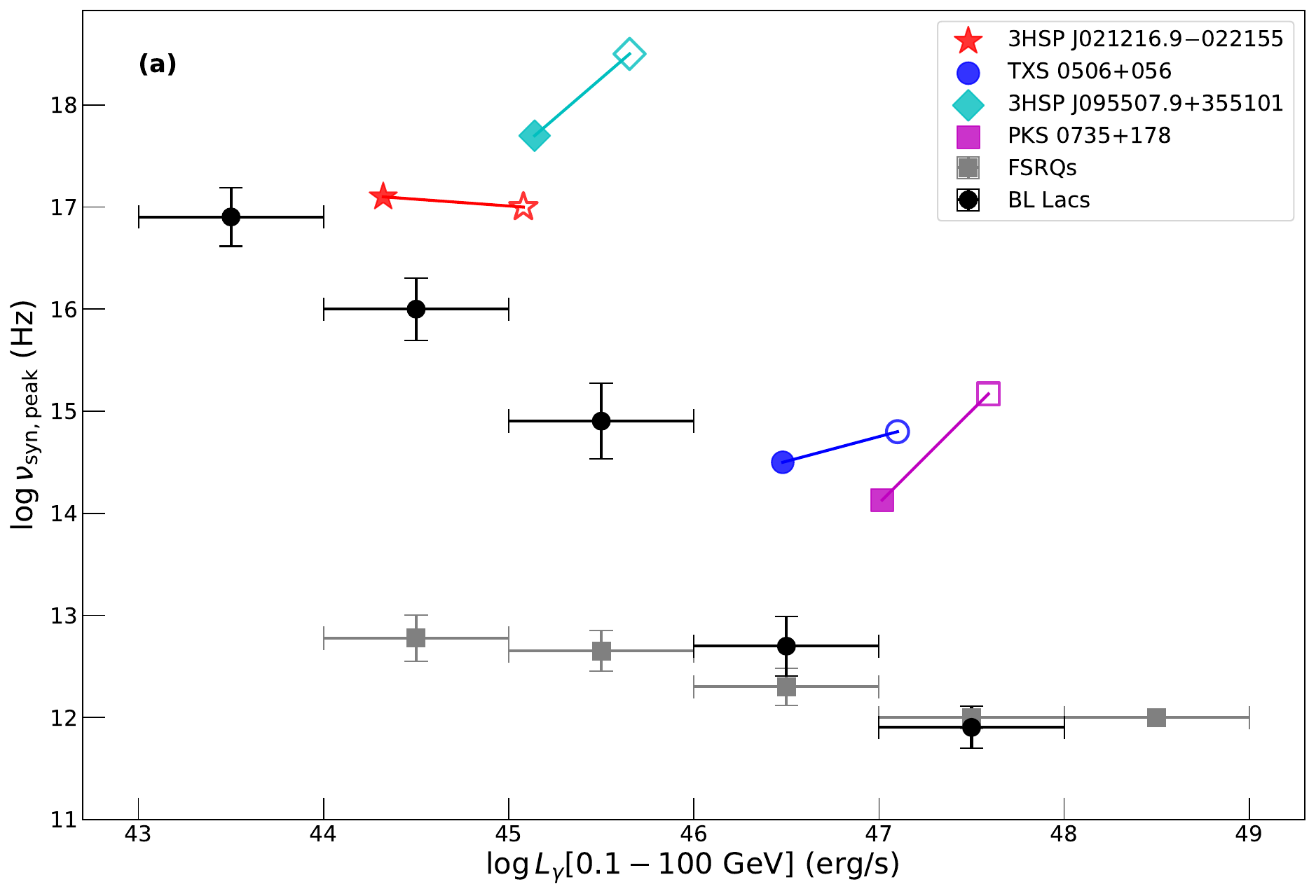}
    \end{minipage}
    \hfill
    \begin{minipage}[c]{0.50\textwidth}
        \centering
        \includegraphics[
            width=\linewidth,
            height=0.78\textheight,
            keepaspectratio
        ]{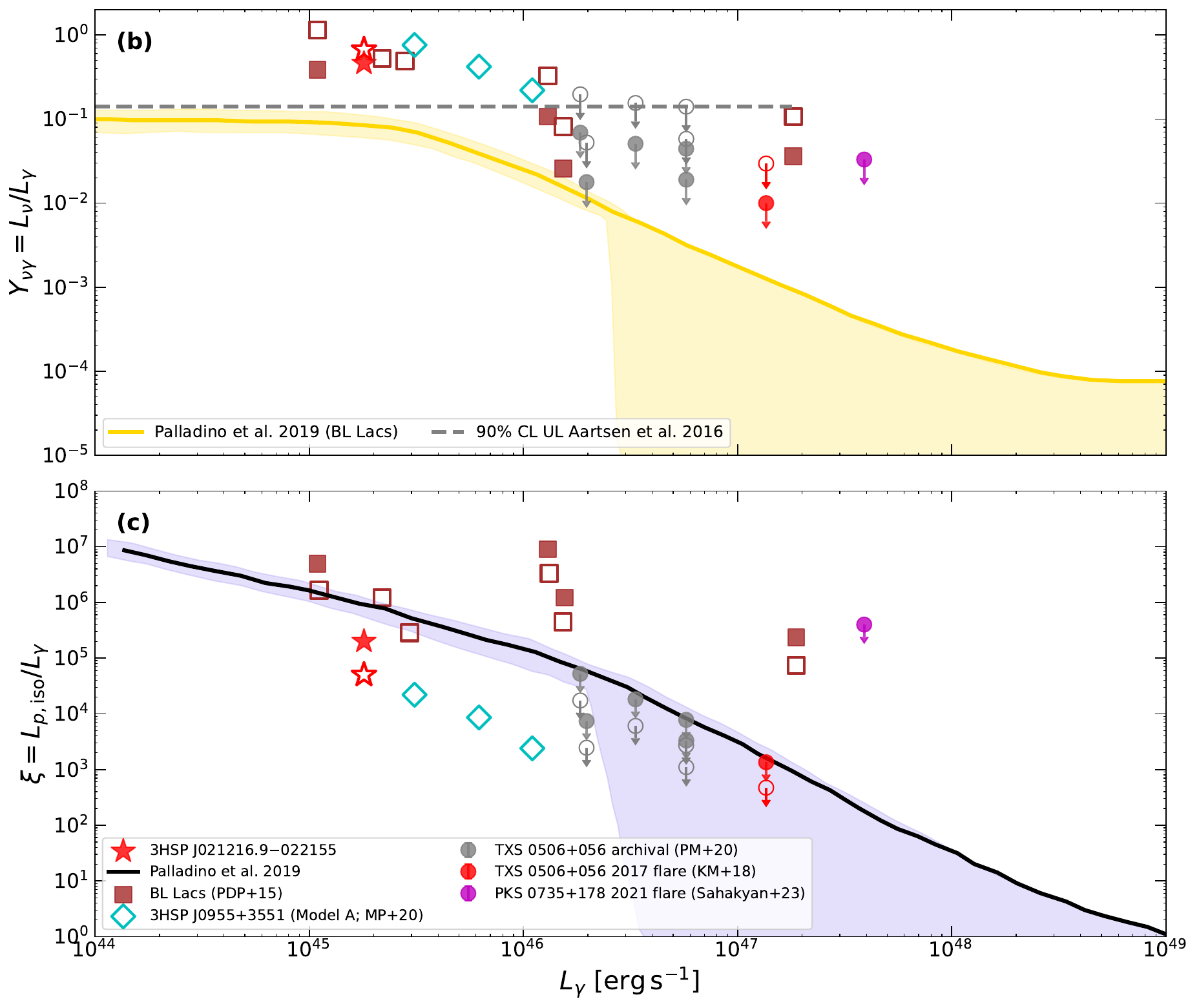}
    \end{minipage}

    \caption{
    Comparison of 3HSP J021216.9$-$022155 with
    neutrino-associated blazars and comparison populations.
    \textbf{(a)} The synchrotron peak frequency
    $\nu_{\rm syn,peak}$ as a function of the
    $\gamma$-ray luminosity $L_\gamma$ integrated over
    0.1--100~GeV.
    The red stars represent 3HSP J021216.9$-$022155,
    while the blue circles, cyan diamonds, and magenta
    squares denote TXS 0506+056 \citep{2019MNRAS.484L.104P},
    3HSP J095507.9+355101 \citep{2020A&A...640L...4G}, and
    PKS 0735+178 \citep{2023MNRAS.519.1396S}, respectively.
    The gray squares and black circles represent the
    binned averages for FSRQs and BL Lacs, respectively,
    from \citet{2017MNRAS.469..255G}.
    For the neutrino-associated sources, filled and
    open symbols represent the long-term $\gamma$-ray
    low state and the epoch around the neutrino arrival,
    respectively, with lines connecting the two states.
    This comparison is qualitative owing to differences
    in observational epochs and SED estimates.
    \textbf{(b)} The neutrino-to-$\gamma$-ray luminosity
    ratio $Y_{\nu\gamma}=L_\nu/L_\gamma$ (upper right panel)
    and \textbf{(c)} the baryon loading factor
    $\xi=L_{p,\mathrm{iso}}/L_\gamma$ (lower right panel)
    as functions of $L_\gamma$ integrated over
    0.1--300~GeV.
    The filled and open red stars represent the
    flare-state results of 3HSP J021216.9$-$022155
    for $s_p=2.0$ and $s_p=1.2$, respectively.
    The cyan diamonds denote 3HSP J095507.9+355101
    (Model A; \citealt{2020ApJ...899..113P}),
    and the brown squares represent the BL Lac sample
    from \citet{2015MNRAS.448.2412P}.
    The gray and red circles with downward arrows indicate
    the upper limits for TXS 0506+056 during its archival
    state \citep{2020ApJ...899..113P} and 2017 flare
    \citep{2018ApJ...864...84K}, respectively.
    The magenta circle with a downward arrow represents
    the upper limit for PKS 0735+178 during its 2021 flare
    \citep{2023MNRAS.519.1396S}.
    The yellow solid curve and shaded region in panel (b)
    show the luminosity-dependent $Y_{\nu\gamma}$ relation
    and its uncertainty range for BL Lacs from
    \citet{2019ApJ...871...41P}, while the gray dashed
    horizontal line indicates the 90\% confidence-level
    upper limit on a universal $Y_{\nu\gamma}$
    from \citet{2016PhRvL.117x1101A}.
    The black solid curve and purple shaded region in
    panel (c) represent the corresponding baryon-loading
    relation and its uncertainty range from
    \citet{2019ApJ...871...41P}. }
    \label{fig:blazar_comparison}
\end{figure*}

As shown in Figure~\ref{fig:blazar_comparison}(a),
3HSP J021216.9$-$022155, together with TXS 0506+056,
PKS 0735+178, and 3HSP J095507.9$+$355101, lies above
the average blazar sequence of
\citet{2017MNRAS.469..255G}.
Although such locations have motivated investigations
of a possible connection between high synchrotron peak
frequencies and neutrino production, no statistically
significant preference has been established
\citep{2022MNRAS.509.4620S}.
Our source is characterized by a relatively low
$\gamma$-ray luminosity and a high synchrotron peak
frequency of $\sim10^{17}$~Hz inferred from our
State II SED modeling.
Compared with the archival state, our source
appears to move predominantly toward higher
$\gamma$-ray luminosities in the
$L_\gamma$--$\nu_{\rm syn,peak}$ plane.
However, the SED modeling of States I and II
suggests an upward shift of the synchrotron peak
by approximately one order of magnitude during
the X-ray brightening.
Despite uncertainties associated with different
observational epochs and SED estimates, this comparison
illustrates the diversity of spectral evolution among
neutrino-candidate blazars.

\subsection{X-Ray Constraints and Energetics of
Neutrino Production}
\label{sec:energetics}

The Swift-XRT observations provide important constraints
on neutrino production, although none was strictly
simultaneous with IceCube-230724A.
The optical emission declined following the neutrino
arrival and reached a relatively low level around
the second XRT observation.
Although the first XRT observation lacks strictly
contemporaneous optical measurements, the X-ray fluxes
measured during the first two observations are comparable.
In contrast, the third XRT observation, obtained
24 days after the neutrino arrival, revealed
substantially brighter and harder X-ray emission
during the rising phase of the optical outburst.
These observations reveal substantial evolution in
the broadband radiative state following the neutrino
event, but do not uniquely constrain the physical
conditions at the time of the neutrino arrival.

Within the adopted leptohadronic models, State II
accommodates a larger hadronic contribution than
State I.
The predicted neutrino detection probability
increases from approximately 2\% to 15\%, assuming
a two-year emission duration.
Since neither X-ray state is known to have persisted
throughout this interval, these probabilities represent
conditional model predictions rather than measures
of the physical association.
The difference between the two model predictions
highlights the importance of contemporaneous X-ray
observations for constraining neutrino production.

Following \citet{2020ApJ...899..113P}, we define
the neutrino-to-$\gamma$-ray luminosity ratio
and the baryon loading factor as
\begin{equation}
Y_{\nu\gamma} =
\frac{L_{\nu,\rm all}(0.1-10~{\rm PeV})}
{L_\gamma(0.1-300~{\rm GeV})},
\qquad
\xi = \frac{L_{p,\rm iso}}
{L_\gamma(0.1-300~{\rm GeV})},
\end{equation}
where $L_{p,\rm iso}$ is the isotropic-equivalent
proton luminosity, approximated here as
$L_{p,\rm iso}\simeq\delta^2 L_p^k$.
The 0.1--300~GeV band is adopted here for comparison
with previous modeling studies, rather than the
0.1--500~GeV band used in our LAT analysis.
For State II, the baseline model with $s_p=2.0$
yields $Y_{\nu\gamma}\simeq0.46$ and
$\xi\simeq2.0\times10^5$.
For comparison, an illustrative model with a harder
proton injection spectrum ($s_p=1.2$) yields
$Y_{\nu\gamma}\simeq0.67$ and $\xi\sim5\times10^4$.
Figures~\ref{fig:blazar_comparison}(b) and (c)
compare our results with values from previous
leptohadronic modeling studies, primarily digitized
from \citet{2020ApJ...899..113P}, with the results
for PKS 0735+178 taken from \citet{2023MNRAS.519.1396S}.
This comparison is qualitative, given possible
differences in the definitions of baryon loading
among the original modeling studies.
The latter values are comparable to those obtained
for Model A of 3HSP J095507.9+355101
($Y_{\nu\gamma}\simeq0.76$ and $\xi\simeq2.2\times10^4$;
\citealt{2020ApJ...899..113P}).
The harder-spectrum model requires a substantially
lower baryon loading while retaining an appreciable
neutrino luminosity, illustrating the potential
impact of the proton injection spectrum on the
energy budget.

Nevertheless, the proton jet power required by our
baseline model, $L_p^k\simeq3.6\times10^{48}$~erg~s$^{-1}$,
is considerably higher than the Eddington luminosity,
\begin{equation}
L_{\rm Edd}\simeq1.26\times10^{47}
\left(\frac{M_{\rm BH}}{10^9\,M_\odot}\right)
~{\rm erg~s^{-1}}.
\end{equation}
For an illustrative black hole mass range of
$10^8$--$10^9\,M_\odot$, the required proton jet
power exceeds the Eddington luminosity by a factor
of $\sim30$--$300$.

The inferred proton power depends on the adopted
model parameters, including the Doppler factor
and the proton injection spectrum.
Our baseline model adopts $\delta=10$ and $s_p=2.0$.
Adopting a harder proton injection spectrum
($s_p=1.2$) reduces the required proton power
by approximately a factor of four while retaining
an appreciable neutrino luminosity.
Large proton energy budgets are a common challenge
in leptohadronic models of candidate neutrino-emitting
blazars
\citep{2019ApJ...881...46R,2020ApJ...899..113P}.

Although transient episodes of super-Eddington
jet power cannot be ruled out during the prolonged
$\gamma$-ray high state, sustaining the inferred
proton power throughout the two-year interval
would pose a substantial energetic challenge
for the adopted one-zone scenario.

The additional hard X-ray--MeV cascade emission and
enhanced intrinsic TeV emission predicted by our
leptohadronic model provide potential observational
diagnostics of hadronic processes.
For similar blazars at lower redshifts, weaker EBL
attenuation may facilitate the detection of the
hadronic TeV component.
Future contemporaneous hard X-ray, MeV, and VHE
observations would therefore be particularly valuable
for testing such neutrino production scenarios.

\subsection{Implications for Low-luminosity HSP Blazars}

Previous studies have suggested a tentative
anticorrelation between $Y_{\nu\gamma}$ and $L_\gamma$
\citep{2020ApJ...899..113P}.
Within the blazar sequence, lower-luminosity BL Lacs
tend to have higher synchrotron peak frequencies
\citep{2017MNRAS.469..255G}.
Their prominent UV and X-ray synchrotron emission
can provide target photons for photohadronic
interactions.
Moreover, relatively strong X-ray emission may
accommodate a larger contribution from secondary
hadronic cascades, provided that the primary
leptonic emission does not already account for
the observed X-ray flux.
The latter effect may partly explain the relatively
high $Y_{\nu\gamma}$ inferred for some low-luminosity
HSP blazars without necessarily implying a higher
intrinsic photomeson production efficiency.
Our comparison of the two X-ray states illustrates
the importance of this observational constraint.

Although \citet{2015MNRAS.452.1877P} adopted a universal
neutrino-to-$\gamma$-ray luminosity ratio of
$Y_{\nu\gamma}=0.8$ for BL Lacs, subsequent IceCube
upper limits on the diffuse neutrino flux at
PeV energies and above constrained this ratio to
$Y_{\nu\gamma}\lesssim0.13$
\citep{2016PhRvL.117x1101A}.
As shown in Figure~\ref{fig:blazar_comparison}(b),
the values inferred for our source, as well as
those for several other low-luminosity BL Lacs,
exceed this population-level upper limit.
However, such high values are not necessarily
excluded for individual sources, particularly
during active states.

Alternatively, \citet{2019ApJ...871...41P} proposed
a blazar-sequence-based scenario in which low-luminosity
BL Lacs with large baryon loading factors
($\xi\gtrsim10^5$) could dominate the diffuse
neutrino flux at high energies while satisfying
IceCube stacking constraints.
Their baseline model further predicts that detectable
$\gamma$-ray--neutrino associations preferentially
originate from nearby BL Lacs with
$L_\gamma\sim10^{45}$~erg~s$^{-1}$ and $z\sim0.1$.
Interestingly, 3HSP J021216.9$-$022155 occupies a
similar parameter space, with $z=0.169$,
an active-state luminosity of
$L_\gamma\simeq1.8\times10^{45}$~erg~s$^{-1}$,
and a modeled baryon loading of
$\xi\simeq2.0\times10^5$ for $s_p=2.0$.
As shown in Figures~\ref{fig:blazar_comparison}(b)
and (c), our models yield higher $Y_{\nu\gamma}$
but lower baryon loading factors than those predicted
by their population-level relations at comparable
$\gamma$-ray luminosities.
Despite these quantitative differences,
3HSP J021216.9$-$022155 provides a valuable case
for investigating neutrino production in
low-luminosity HSP blazars within the framework
of such population models.

While existing stacking and multiplet constraints
disfavor blazars as the dominant contributors to
the diffuse neutrino flux around 100~TeV
\citep{2020ApJ...890...25Y}, the predicted multi-PeV
neutrino emission of our source motivates further
investigations of HSP blazars at higher neutrino
energies \citep{2024A&A...689A.147R}.
Nevertheless, the neutrino luminosity inferred for
an individual active source cannot be directly
extrapolated to the population, whose contribution
depends on the luminosity function, source evolution,
neutrino production efficiency, and activity duty cycle.
Our results highlight the importance of accounting
for activity-dependent neutrino production when
assessing the potential contribution of low-luminosity
HSP blazars to the diffuse astrophysical neutrino flux.

\section{Summary}
\label{sec:summary}

We have investigated the possible association of
IceCube-230724A with the relatively low-luminosity
HSP BL Lac object 3HSP J021216.9$-$022155
($z=0.169$) through multiwavelength observations
and leptohadronic SED modeling.
The source lies within the updated 50\% neutrino
localization region, with chance spatial coincidence
probabilities of 6.45\% and 0.566\% for the full
and activity-selected FL16Y samples, respectively,
the latter being an exploratory estimate.
The neutrino arrived during an approximately two-year
$\gamma$-ray high state with an average
0.1--500~GeV luminosity of
$\sim1.8\times10^{45}$~erg~s$^{-1}$
and a hardened photon index of $\Gamma_\gamma=1.76\pm0.08$.
Four VHE photons, including one reaching $\sim431$~GeV,
were detected during the broader period of enhanced
$\gamma$-ray activity preceding the neutrino arrival.
The source also exhibited long-term infrared and
optical brightening, followed by renewed optical
and X-ray activity after the neutrino event.

Within the adopted leptohadronic models,
the enhanced X-ray state accommodates a substantially
higher neutrino flux than the faint state.
Assuming a two-year neutrino emission duration,
the predicted IceCube detection probability increases
from approximately 2\% in the faint X-ray state
to 15\% in the enhanced state.
These estimates depend on the adopted model parameters,
emission states, and assumed duration.
The enhanced-state model with $s_p=2.0$ yields
$Y_{\nu\gamma}\simeq0.46$ and $\xi\simeq2\times10^5$,
but requires a substantial proton jet power of
$L_p^k\simeq3.6\times10^{48}$~erg~s$^{-1}$.
A harder proton injection spectrum alleviates
this energetic requirement.
The predicted hard X-ray--MeV cascade emission
and enhanced intrinsic TeV emission provide
potential observational diagnostics of hadronic
processes.

Taken together, these results make
3HSP J021216.9$-$022155 a promising candidate
counterpart to IceCube-230724A, although a physical
association remains unconfirmed.
Its relatively low $\gamma$-ray luminosity and high
synchrotron peak frequency, together with the large
baryon loading inferred from our leptohadronic
modeling, are particularly relevant to the scenario
in which low-luminosity BL Lacs could dominate
the diffuse astrophysical neutrino flux at high
energies.
3HSP J021216.9$-$022155 thus provides a valuable
case for investigating neutrino production in
low-luminosity HSP blazars and assessing their
potential contribution to the diffuse astrophysical
neutrino flux.

\begin{acknowledgements}

This work was supported in part by the National Natural
Science Foundation of China (NSFC) under grants 12473049 and U2031120.

This research made use of publicly available data
from the IceCube Neutrino Observatory, the NASA/IPAC
Extragalactic Database (NED), and the SIMBAD database,
operated at CDS, Strasbourg, France. We thank the developers of the AM$^3$ code
\citep{2024ApJS..275....4K} for making their
leptohadronic modeling software publicly available.

Software used in this work: Fermitools,
HEASoft,
XSPEC,
AM$^3$ \citep{2024ApJS..275....4K},
Astropy \citep{2013A&A...558A..33A,
2018AJ....156..123A,2022ApJ...935..167A},
Matplotlib \citep{hunter2007matplotlib},
pandas \citep{reback2020pandas},
NumPy \citep{2020Natur.585..357H},
SciPy \citep{2020NatMe..17..261V}.
\end{acknowledgements}

\bibliographystyle{aa}
\bibliography{refs}

\end{document}